\documentclass[reprint,aps,pra,superscriptaddress,amsmath,amssymb,floatfix]{revtex4-2}

\usepackage[T1]{fontenc}
\usepackage{lmodern}
\usepackage[utf8]{inputenc}
\usepackage{textcomp}
\usepackage{bm}
\usepackage{graphicx}
\graphicspath{{figures/}}
\usepackage{microtype}
\usepackage[colorlinks=true,allcolors=blue]{hyperref}
\usepackage{newunicodechar}
\newunicodechar{−}{\ensuremath{-}}

\newcommand{\Cn}{C_n^{2}}                 
\newcommand{\Cnb}{\tilde C_n^{2}}         
\newcommand{\units}{\,\mathrm{m}^{-2/3}}
\newcommand{\lcorr}{l_{\mathrm{corr}}}
\DeclareMathOperator{\sinc}{sinc}

\newcommand{\Sref}[1]{\ifcsname sref@#1\endcsname\csname sref@#1\endcsname\else\textbf{??}\fi}
\expandafter\def\csname sref@FirstPage\endcsname{}
\expandafter\def\csname sref@LastBibItem\endcsname{30}
\expandafter\def\csname sref@LastPage\endcsname{}
\expandafter\def\csname sref@eq:Cphi\endcsname{S68}
\expandafter\def\csname sref@eq:DK\endcsname{S18}
\expandafter\def\csname sref@eq:Dbeta\endcsname{S30}
\expandafter\def\csname sref@eq:Delta1\endcsname{S72}
\expandafter\def\csname sref@eq:DeltaJ\endcsname{S61}
\expandafter\def\csname sref@eq:Dheur\endcsname{S25}
\expandafter\def\csname sref@eq:Dn\endcsname{S21}
\expandafter\def\csname sref@eq:Dn2\endcsname{S22}
\expandafter\def\csname sref@eq:Dnres\endcsname{S24}
\expandafter\def\csname sref@eq:Dratio\endcsname{S37}
\expandafter\def\csname sref@eq:Dres\endcsname{S62}
\expandafter\def\csname sref@eq:Dresfull\endcsname{S66}
\expandafter\def\csname sref@eq:Dw\endcsname{S16}
\expandafter\def\csname sref@eq:G\endcsname{S35}
\expandafter\def\csname sref@eq:G4\endcsname{S39}
\expandafter\def\csname sref@eq:Ipalt\endcsname{S29}
\expandafter\def\csname sref@eq:Ipdef\endcsname{S26}
\expandafter\def\csname sref@eq:Ipres\endcsname{S27}
\expandafter\def\csname sref@eq:K\endcsname{S47}
\expandafter\def\csname sref@eq:Kbeta\endcsname{S71}
\expandafter\def\csname sref@eq:Lambda\endcsname{S7}
\expandafter\def\csname sref@eq:Psi\endcsname{S8}
\expandafter\def\csname sref@eq:Psirho\endcsname{S9}
\expandafter\def\csname sref@eq:Rbetader\endcsname{S36}
\expandafter\def\csname sref@eq:Rpsi\endcsname{S10}
\expandafter\def\csname sref@eq:S2avg\endcsname{S53}
\expandafter\def\csname sref@eq:S2strong1\endcsname{S56}
\expandafter\def\csname sref@eq:S2strong2\endcsname{S58}
\expandafter\def\csname sref@eq:S2weak\endcsname{S54}
\expandafter\def\csname sref@eq:Tupm\endcsname{S51}
\expandafter\def\csname sref@eq:WS\endcsname{S69}
\expandafter\def\csname sref@eq:avg\endcsname{S14}
\expandafter\def\csname sref@eq:avgK\endcsname{S19}
\expandafter\def\csname sref@eq:avgbeta\endcsname{S31}
\expandafter\def\csname sref@eq:c1\endcsname{S73}
\expandafter\def\csname sref@eq:cas\endcsname{S38}
\expandafter\def\csname sref@eq:cn2lev\endcsname{S52}
\expandafter\def\csname sref@eq:dq\endcsname{S1}
\expandafter\def\csname sref@eq:dxi\endcsname{S15}
\expandafter\def\csname sref@eq:ell\endcsname{S45}
\expandafter\def\csname sref@eq:exponents\endcsname{S42}
\expandafter\def\csname sref@eq:fresnel\endcsname{S12}
\expandafter\def\csname sref@eq:friedint\endcsname{S67}
\expandafter\def\csname sref@eq:gainw\endcsname{S59}
\expandafter\def\csname sref@eq:gauss\endcsname{S6}
\expandafter\def\csname sref@eq:kappab\endcsname{S74}
\expandafter\def\csname sref@eq:l1\endcsname{S75}
\expandafter\def\csname sref@eq:lc\endcsname{S76}
\expandafter\def\csname sref@eq:meet\endcsname{S63}
\expandafter\def\csname sref@eq:psidef\endcsname{S3}
\expandafter\def\csname sref@eq:psirho\endcsname{S5}
\expandafter\def\csname sref@eq:pumpexp\endcsname{S11}
\expandafter\def\csname sref@eq:r0aK\endcsname{S20}
\expandafter\def\csname sref@eq:rbeta\endcsname{S57}
\expandafter\def\csname sref@eq:rytov\endcsname{S13}
\expandafter\def\csname sref@eq:scint\endcsname{S33}
\expandafter\def\csname sref@eq:sep\endcsname{S48}
\expandafter\def\csname sref@eq:subst\endcsname{S34}
\expandafter\def\csname sref@eq:threeterm\endcsname{S32}
\expandafter\def\csname sref@eq:upm\endcsname{S49}
\expandafter\def\csname sref@eq:uv\endcsname{S40}
\expandafter\def\csname sref@eq:varmatch\endcsname{S65}
\expandafter\def\csname sref@eq:vminus\endcsname{S43}
\expandafter\def\csname sref@eq:zernike\endcsname{S60}
\expandafter\def\csname sref@eq:zetagauss\endcsname{S2}
\expandafter\def\csname sref@fig:beta4\endcsname{S2}
\expandafter\def\csname sref@fig:geometry\endcsname{S1}
\expandafter\def\csname sref@fig:lcorrlaw\endcsname{S4}
\expandafter\def\csname sref@fig:lcorrsteps\endcsname{S3}
\expandafter\def\csname sref@sec:Ip\endcsname{S3.4}
\expandafter\def\csname sref@sec:beta4\endcsname{S3.7}
\expandafter\def\csname sref@sec:checks\endcsname{S9.2}
\expandafter\def\csname sref@sec:code\endcsname{S9}
\expandafter\def\csname sref@sec:compare\endcsname{S1}
\expandafter\def\csname sref@sec:delta\endcsname{S8}
\expandafter\def\csname sref@sec:fried\endcsname{S7.1}
\expandafter\def\csname sref@sec:gain\endcsname{S6}
\expandafter\def\csname sref@sec:gainbeta\endcsname{S7}
\expandafter\def\csname sref@sec:lcorr\endcsname{S7.4}
\expandafter\def\csname sref@sec:modal\endcsname{S6.3}
\expandafter\def\csname sref@sec:numerics\endcsname{S4.3}
\expandafter\def\csname sref@sec:pumpgain\endcsname{S4.5}
\expandafter\def\csname sref@sec:reduction\endcsname{S4}
\expandafter\def\csname sref@sec:scint\endcsname{S3.6}
\expandafter\def\csname sref@sec:sqerr\endcsname{S4.4}
\expandafter\def\csname sref@sec:state\endcsname{S2}
\expandafter\def\csname sref@sec:turb\endcsname{S3}
\expandafter\def\csname sref@sec:zernike\endcsname{S5}
\expandafter\def\csname sref@sec:zvar\endcsname{S7.2}
\expandafter\def\csname sref@tab:compare\endcsname{S1}
\expandafter\def\csname sref@tab:constants\endcsname{S4}
\expandafter\def\csname sref@tab:k136\endcsname{S3}
\expandafter\def\csname sref@tab:lcorr\endcsname{S2}
\expandafter\def\csname sref@tab:map\endcsname{S5}
\expandafter\def\csname sref@tab:scripts\endcsname{S6}

\begin{document}

\title{Adaptive mitigation of non-Kolmogorov atmospheric turbulence in free-space biphoton quantum communication}

\author{Vikas Kumar Prajapati}

\affiliation{Department of Physics, Institute of Science, Banaras Hindu University, Varanasi-221005, India}
\author{Aviral Kumar Pandey}
\affiliation{Department of Physics, Institute of Science, Banaras Hindu University, Varanasi-221005, India}
\author{Ravi Kamal Pandey}
\affiliation{Department of Physics, Institute of Science, Banaras Hindu University, Varanasi-221005, India}
\author{Manoj Kumar Mishra}
\affiliation{Space Applications Centre, Indian Space Research Organisation (ISRO), Ahmedabad-380015, Gujarat, India}
\author{Devendra Kumar Mishra}
\email{kndmishra@gmail.com}
\affiliation{Department of Physics, Institute of Science, Banaras Hindu University, Varanasi-221005, India}

\begin{abstract}
In free-space quantum communication, secure and efficient communication is achieved by using entangled photon pairs due to their quantum correlations. When photons travel through the atmosphere, their spatial quantum correlations get distorted due to turbulence resulting in reduced efficiency of quantum communication. We study this effect in a generalized non-Kolmogorov atmospheric turbulence channel and how the distortion can be mitigated by using adaptive optics. We investigate how different atmospheric turbulence conditions affect the propagation of photons and numerically calculated the number of entangled photon pairs detection for ground-to-ground quantum communication. This exact numerical result finds the relative error of using quadratic approximation, earlier work for Kolmogorov turbulence. Atmospheric turbulence does not change the total number of entangled photon pairs, it only spreads them over a larger area and lowering the peak rate of spatial quantum correlation function. Adaptive correction reduced this spreading for both pump (fully and partially). We also show that partially coherent pump, less affected by turbulence,  required a longer integration time to achieve the same number of detected entangled photon pairs as fully coherent pump.
\end{abstract}
\maketitle
\section{Introduction}
\label{sec:intro}
Entangled photon pairs generated through spontaneous parametric down conversion (SPDC)~\cite{HongMandel1985} are an important resource for quantum communication such as quantum key distribution and quantum teleportation~\cite{Ekert1991,Bouwmeester1997}. Free-space quantum communication requires entangled photon pairs to be distributed over long distances~\cite{GonzalezRaya2024}. In a real-world scenario, entanglement distribution has been achieved over 144~km between two ground stations~\cite{Ursin2007}, while satellite quantum links have been achieved over 1000~km~\cite{Yin2017,Liao2017,Yin2020}. 

The entangled photon pairs have strong correlations in transverse position and momentum degree of freedom~\cite{Howell2004,Walborn2010}. However, when photons travel through an atmospheric channel, an inevitable random phase is introduced to each photon due to turbulence. Consequently, the quantum correlations between the photons are reduced, which is evident in the coincidence count detection rate~\cite{SemenovVogel2010,JhaTylerBoyd2010,Roux2011,Ibrahim2013,Zhang2016,Klen2023QuantumChannels}. 

Atmospheric turbulence is described by random fluctuations in the refractive index of air over a wide range of spatial scales. These fluctuations produce random phase variations during propagation through the atmosphere. As a result, the lateral coherence length $\alpha$ between two transverse points decreases with an increase in their separation~\cite{Yura1973}.
Recent studies assume atmospheric turbulence follows Kolmogorov model with a power-law spectrum proportional to $\varkappa^{-11/3}$, where $\varkappa$ is the spatial wavenumber, which is related to spatial scale~\cite{Kolmogorov1941,Tatarskii1961}. However, atmospheric stratification and intermittency can cause deviations from the Kolmogorov spectrum and are modeled using generalized power-law~\cite{Wyngaard1992,Birnir2013}. Such deviations have also been reported in experimental measurements~\cite{Kyrazis1994,Golbraikh2006,Zilberman2008}, and commonly described by generalized non-Kolmogorov power-law spectra, $\Phi_n(\varkappa)\propto\varkappa^{-\beta}$, with $3<\beta<4$~\cite{Stribling1994,Toselli2008}. The effects of non-Kolmogorov turbulence have been investigated in laser propagation~\cite{Toselli2008,Bai2024NonKolmogorov}, wavefront statistics~\cite{Boreman1996,Rao2000}, and orbital-angular-momentum entanglement~\cite{Yan2022}.

Mitigating the effects of atmospheric turbulence is an important part of research, and there are two ways to achieve it. The first approach is to modify the source coherence by making it partially coherent, as partially coherent beams are less affected by atmospheric turbulence~\cite{WangPlonus1979,GburWolf2002,RicklinDavidson2002,Kang2024PartialCoherence,Yao2025PartialCoherence}. Phehlukwayo \textit{et al.}~\cite{Phehlukwayo2020} experimentally demonstrated this method and derived an analytical expression for the coincidence rate using quadratic approximation in  Kolmogorov atmospheric turbulence. The second approach is to correct the distorted turbulent wavefront using adaptive optics (AO)~\cite{Hardy1998,Tyson2015}. AO has been used in several quantum communication protocols~\cite{Gruneisen2021,Leonhard2018,Sorelli2019,Scarfe2025FastAO,Sayat2026CVQKD}, but has not been studied for the case of biphotonic states. These approaches have so far been studied only for Kolmogorov turbulence and their extension for non-Kolmogorov turbulence, particularly for biphoton states and their coincidence count detection, has not been explored.

In the present work, we investigate the propagation of biphotonic states through non-Kolmogorov atmospheric turbulence for fully and partially coherent pump sources in ground-to-ground communication. 
We derive the lateral coherence length for non-Kolmogorov atmospheric turbulence with the help of generalized power-law spectra. 
We then evaluate the coincidence count rate numerically using the exact phase structure function without quadratic approximation. 
We have numerically simulated AO model in non-Kolmogorov atmospheric turbulence by using Zernike-based wavefront correction that helps us to determine the coincidence count rate between the entangled photon pair.
It is found that our model mitigates non-Kolmogorov atmospheric turbulence for fully and partially coherent pump. 

We have organized our present work as follows: 
In Section~\ref{sec:coincidence} we have calculated the coincidence count rate for the biphotonic state by considering non-Kolmogorov atmospheric turbulence. Sec.~\ref{sec:zernike} develops the framework of AO by using Zernike-based wavefront correction in the same turbulent region; 
In Sec.~\ref{sec:results} we have shown the manner in which quantum correlations get distorted with increase in turbulence strength in non-Kolmogorov regime. We obtained relative error between the exact value of Kolmogorov-$5/3$ power-law and its quadratic approximation with increasing turbulence strength. Finally, We have discussed methods to mitigate such distortions. The above results have been shown for both partially and fully coherent pump over 20 km propagation distance.
Sec.~\ref{sec:conclusion} presents the conclusion of our work.

\section{Coincidence rate of a biphoton state in turbulence}
\label{sec:coincidence}
\begin{figure}[t]
\centering
\includegraphics[width=\columnwidth]{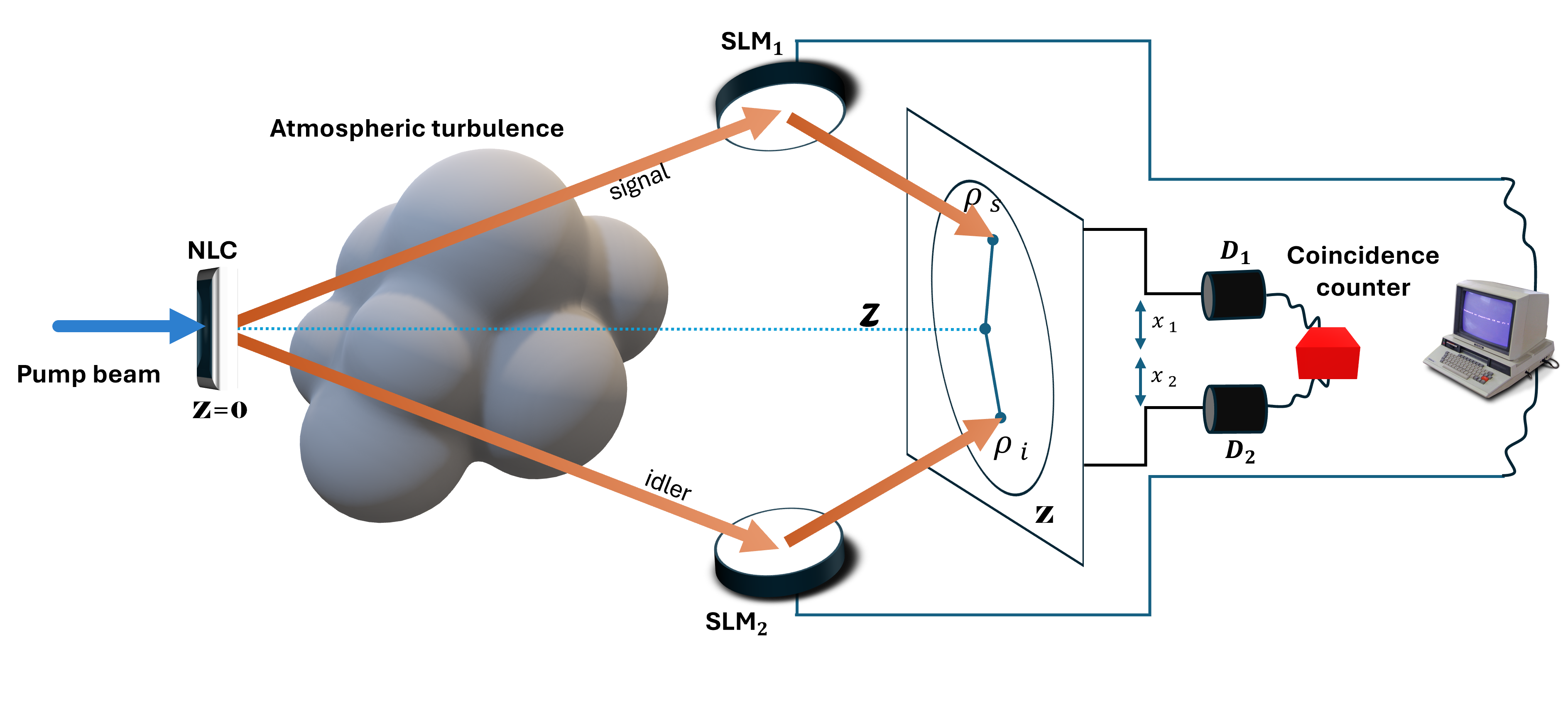}
\caption{Schematic of the free-space biphoton state propagation in atmospheric turbulence, mitigating its effect using SLM's and then detected at detectors for measuring coincidence counts.}
\label{fig:setup}
\end{figure}

Free-space quantum communication refers to the transfer of a photon pair through an optical channel that can be affected by atmospheric turbulence. Fig.~\ref{fig:setup} shows its propagation and mitigation. 
In this section, we discuss the generation of biphotonic state at the crystal plane, its propagation through the atmospheric turbulence, and calculate the coincidence count rate at the detector plane.
\subsection{Biphoton state and coincidence count rate}
\label{sec:state}
When a monochromatic pump of frequency $\omega_p$ interacts with a nonlinear crystal of length $L$ at $z=0$, it generate signal($s$) and idler($i$) photons of frequencies $\omega_s$ and $\omega_i$ by SPDC.

The two-photon state at the output face of the crystal is~\cite{HongMandel1985,Monken1998,Walborn2010}
\begin{equation}
|\psi\rangle=\iint d\bm{q}_s\,d\bm{q}_i\;\eta(\bm{q}_s,\bm{q}_i)\,\hat a^{\dagger}_{\bm{q}_s}\hat a^{\dagger}_{\bm{q}_i}|0,0\rangle,
\label{eq:state}
\end{equation}
where $|0,0\rangle$ is the vacuum, $\hat a^{\dagger}_{\bm{q}_b}$ ($b=s,i$) creates a photon with transverse wave vector $\bm{q}_b$, and $\eta(\bm{q}_s,\bm{q}_i)=U_p(\bm{q}_s+\bm{q}_i)\,\zeta(\bm{q}_s,\bm{q}_i)$. Here $U_p$ is the angular spectrum of the pump, evaluated at $\bm{q}_p=\bm{q}_s+\bm{q}_i$ because transverse momentum is conserved~\cite{Monken1998}, and phase-matching function~\cite{Saleh2000,Walborn2010} is
\begin{equation}
\zeta(\bm{q}_s,\bm{q}_i)=\sinc\!\left({\Delta q\,L}/{2}\right)e^{-i\Delta q\,L/2},
\label{eq:pm}
\end{equation}
with $\Delta q=(q_p^{2}/2k_p)-(q_s^{2}/2k_s)-(q_i^{2}/2k_i)$, $k_c$ ($c=p,s,i$) being the wave numbers. At the detectors, the positive-frequency field operators are~\cite{MandelWolf1995,Saleh2000}
\begin{equation}
\hat E^{(+)}_b(x_b,t)=\int d\bm{q}_b\; H_b(x_b,\bm{q}_b)\,e^{-i\omega_b t}\,\hat a_{\bm{q}_b},
\label{eq:field}
\end{equation}
where $x_b$ is the position of detector $b$ ($x_s=x_1$, $x_i=x_2$) and $H_b$ is the transfer function of the path from the crystal to that detector, including the turbulence. The coincidence count rate is the second-order quantum correlation function~\cite{Glauber1963,Monken1998}
\begin{equation}
R(x_1,x_2)=\langle\psi|\hat E^{(-)}_s(x_1)\hat E^{(-)}_i(x_2)\hat E^{(+)}_i(x_2)\hat E^{(+)}_s(x_1)|\psi\rangle .
\label{eq:R}
\end{equation}
Substituting Eqs.~\eqref{eq:state}--\eqref{eq:field} into Eq.~\eqref{eq:R} and transforming to the transverse positions $\bm{\rho}_b$ gives~\cite{Phehlukwayo2020}
\begin{multline}
R(x_1,x_2)=\int d\bm{\rho}_s\,d\bm{\rho}_i\,d\bm{\rho}_s'\,d\bm{\rho}_i'\;W(\bm{\rho}_s,\bm{\rho}_i;\bm{\rho}_s',\bm{\rho}_i')\\
\times\big\langle h_s^{*}(x_1,\bm{\rho}_s')\,h_i^{*}(x_2,\bm{\rho}_i')\,h_s(x_1,\bm{\rho}_s)\,h_i(x_2,\bm{\rho}_i)\big\rangle,
\label{eq:Rrho}
\end{multline}
where $h_b$ is the inverse Fourier transform of $H_b$ and $\langle\cdots\rangle$ is the ensemble average over the turbulence. $W$ is two-photon cross-correlation function and written as~\cite{QiuShe2012}
\begin{equation}
W=\big\langle U_p(\bm{y})\,U_p^{*}(\bm{y}')\big\rangle\,\Lambda(\bm{\rho}_s-\bm{\rho}_i)\,\Lambda^{*}(\bm{\rho}_s'-\bm{\rho}_i').
\label{eq:W}
\end{equation}
It contains the pump field $U_p$, evaluated at the mean positions $\bm{y}=(\bm{\rho}_s+\bm{\rho}_i)/2$ and $\bm{y}'=(\bm{\rho}_s'+\bm{\rho}_i')/2$ of the two photons, and the Fourier transform $\Lambda$ of phase-matching function, evaluated at their separations. We take the pump to be a Gaussian Schell-model source~\cite{CollettWolf1978,MandelWolf1995},
\begin{equation}
\big\langle U_p(\bm{y})\,U_p^{*}(\bm{y}')\big\rangle=A_p\exp\!\left(-\frac{y^{2}+y'^{2}}{4\sigma^{2}}-\frac{|\bm{y}-\bm{y}'|^{2}}{2\delta^{2}}\right),
\label{eq:gsm}
\end{equation}
with beam width $\sigma$ and transverse coherence length $\delta$ of the pump at the crystal, with $\delta\to\infty$ being a fully coherent pump.
\subsection{Propagation through turbulence}
\label{sec:propagation}
When photon travels through atmospheric turbulence from crystal plane $\epsilon_b$  to the detector $\rho_b$. The propagation explained by Fresnel propagator~\cite{Goodman2005} as in the extended Huygens-Fresnel principle~\cite{LutomirskiYura1971,Yura1972,PhysRevA.61.023801}, with complex phase perturbation $\varphi_b$, introduced by atmospheric turbulence, and given by~\cite{PhysRevA.61.023801}
\begin{equation}
h_b(\rho_b,\epsilon_b)=\sqrt{(-{ik_b}/{2\pi z}})\;
  e^{ik_b(\rho_b-\epsilon_b)^{2}/2z+\varphi_b(\rho_b,\epsilon_b)},
\label{eq:h}
\end{equation} 
The separation between two path at the crystal plan is $\epsilon_d\equiv\epsilon_b-\epsilon_b'=0$ and at the detector plane is $\rho_d\equiv\rho_b-\rho_b'$. Hence, the ensemble average of turbulence-induced phase factor for Kolmogorov turbulence is~\cite{Wang:79, Cai:08, Ricklin:02}
\begin{equation}
\big\langle\exp[\varphi_b^{*}(\epsilon_b,\rho_b')+\varphi_b(\epsilon_b,\rho_b)]\big\rangle=\exp\!\left[-\tfrac12D(\rho_d)\right],
\label{eq:waveavg}
\end{equation}
since the two paths are separated by $(1-\xi/z)\rho_d$ at a distance $\xi$ from the crystal, the structure function is written as~\cite{Fried1967,AndrewsPhillips2005}
\begin{multline}
D(\rho_d)=8\pi^{2}k_b^{2}\int_0^{z}\!d\xi\int_0^{\infty}\!d\varkappa\,\varkappa\,\Phi_n(\varkappa)\\
\times\Big[1-J_0\big(\varkappa(1-\xi/z)|\rho_d|\big)\Big],
\label{eq:Dwave}
\end{multline}
where $\Phi_n$ is the spectrum of the refractive-index fluctuations and $J_0$ the Bessel function~\cite{AndrewsPhillips2005}.

For Kolmogorov power spectrum $\Phi_n=0.033\,\Cn\varkappa^{-11/3}$, with turbulence strength $\Cn$~\cite{Kolmogorov1941,Tatarskii1961}, from Eqs.~\eqref{eq:waveavg} and \eqref{eq:Dwave} we get the familiar result~\cite{WangPlonus1979,AndrewsPhillips2005,Phehlukwayo2020}
\begin{equation}
\big\langle\exp[\varphi_b^{*}+\varphi_b]\big\rangle=\exp\!\left[-\left(|\rho_d| / \alpha_b\right)^{5/3}\right],\\
\label{eq:alphaK}
\end{equation}
with lateral coherence length $\alpha_b=\left(0.55\,\Cn k_b^{2}z\right)^{-3/5}$.
\textbf{\emph{Non-Kolmogorov turbulence:}} The atmospheric turbulence is described with an arbitrary exponent and finite inner and outer scales by the generalized von K\'arm\'an spectrum~\cite{Toselli2008,TangGuo2014},
\begin{equation}
\Phi_n(\varkappa)=\mathcal{A}(\beta)\,\Cnb\,\frac{\exp(-\varkappa^{2}/\varkappa_m^{2})}{(\varkappa^{2}+\varkappa_0^{2})^{\beta/2}},
\label{eq:vonkarman}
\end{equation}
where $\varkappa_0=2\pi/L_0$ and $\varkappa_m\propto1/l_0$ with outer and inner scales $L_0$ and $l_0$, and $\Cnb$ is the generalized turbulence strength. Removing two cutoffs, $\varkappa_0\to0$ and $\varkappa_m\to\infty$, leaves the power-law as non-Kolmogorov spectrum~\cite{Stribling1994,Toselli2008}
\begin{equation}
\Phi_n(\varkappa)=\mathcal{A}(\beta)\,\Cnb\,\varkappa^{-\beta},
\label{eq:powerlaw}
\end{equation}
where $\mathcal{A}(\beta)=\Gamma(\beta-1)\cos(\pi\beta/2)/4\pi^{2}$. For $\beta=11/3$, Eq. (13) becomes the Kolmogorov spectrum with $\mathcal{A}(11/3)=0.033$ and $\Cnb=\Cn$.

The exponent $\beta$ shows how the refractive-index fluctuations are distributed over eddies of size $\sim1/\varkappa$ and $\beta$ lies between 3 and 4. The shallow spectra ($\beta\to3$) increase the phase difference approx linearly with separation, indicating stronger phase variations at small scales. The steep spectra ($\beta\to4$) increase it nearly quadratically, and larger eddies contribute more significantly to the phase distortion. With $\beta=11/3$, the Kolmogorov −5/3 law ($\beta-2=5/3$) introduced by Kolmogorov ~\cite{kolmogorov1968local} which follows from the two-thirds law of Kolmogorov's theory of turbulent energy cascade.~\cite{Kolmogorov1941,Tatarskii1961}. We substitute $x=\varkappa(1-\xi/z)|\rho_d|$ in Eq.~\eqref{eq:Dwave} and also take the power spectrum value from Eq.~\eqref{eq:powerlaw}. Then, as the integral over the path for spherical beam gives $\int_0^z(1-\xi/z)^{\beta-2}d\xi=z/(\beta-1)$, the structure function~\eqref{eq:Dwave} becomes
\begin{equation}
D(\rho_d)={F_\beta}\,k_b^{2}\Cnb z\,|\rho_d|^{\beta-2}/{(\beta-1)},
\label{eq:Dbeta}
\end{equation}
where $F_\beta=8\pi^{2}\mathcal{A}(\beta)\,I_{\beta-2}$ and $I_\beta$ is the integration value of the given bessel function in Eq.~\eqref{eq:Dwave} . With the help of Eq.~\eqref{eq:Dbeta}, the ensemble average of the turbulence-induced phase
factor for non-Kolmogorov turbulence  is written as
\begin{equation}
\big\langle\exp[\varphi_b^{*}+\varphi_b]\big\rangle=\exp\!\left[-\left({|\rho_d|}/{\alpha_b}\right)^{\beta-2}\right],\\
\label{eq:alphabeta}
\end{equation}
with $\alpha_b=\left(c_\beta\,\Cnb k_b^{2}z\right)^{-1/(\beta-2)}$ and $ c_\beta=F_\beta/{2(\beta-1)}$. The Eq.~\eqref{eq:alphabeta} is a generalized form of Eq.~\eqref{eq:alphaK}. The factor $F_\beta$ is the plane-wave coefficient of the structure function~\cite{Baykal2013}. For $\beta=11/3$, $F_{11/3}=2.914$, the Kolmogorov phase structure function for plane wave becomes $2.91k_b^{2}\Cn z\,|\rho_d|^{5/3}$~\cite{AndrewsPhillips2005}, and for spherical wave, it is $1.47k_b^{2}\Cn z\,|\rho_d|^{5/3}$~\cite{AndrewsPhillips2005}. 
Equation~\eqref{eq:alphabeta} reduces to Eq.~\eqref{eq:alphaK} for Kolmogorov turbulence, with the coefficient $c_\beta=0.55$  of Refs.~\cite{WangPlonus1979,Phehlukwayo2020}.

The generalized turbulence strength $\Cnb$ is related to turbulence strength using equal scintillation as ~\cite{Baykal2011}
\begin{equation}
\Cnb=R_\beta\,\Cn,
\label{eq:Rbeta}
\end{equation}
with $
R_\beta=\frac{G(11/3)}{G(\beta)}\left(\frac{\lambda_sz}{2\pi}\right)^{11/6-\beta/2}$, where $\lambda_s$ is the signal wavelength and
\begin{equation}
G(\beta)=-\frac{\Gamma(\beta-1)\Gamma(1-\beta/2)\Gamma^{2}(\beta/2)}{\Gamma(\beta)}\cos\frac{\pi\beta}{2}\sin\frac{\pi\beta}{4}.
\label{eq:Gbeta}
\end{equation}
Obviously, for $\beta=11/3$, $R_\beta=1$.

\textbf{\emph{Quadratic approximation:}} For Kolmogorov turbulence, the Kolmogorov -5/3 law is often replaced by approximate -2~\cite{WangPlonus1979,AndrewsPhillips2005},
\begin{equation}
\big\langle\exp[\varphi_b^{*}+\varphi_b]\big\rangle\simeq\exp\!\left(-{\rho_d^{2}}/{\alpha_b^{2}}\right),
\label{eq:quad}
\end{equation}
which makes the whole coincidence integral Gaussian. For a non-Kolmogorov exponent $\beta$ , the coincidence rate computed with the exact method, by numerical integration (Sec.~\ref{sec:numerics}).

\subsection{Coincidence rate as a two-dimensional integral}
\label{sec:reduction}
In the paraxial regime, the phase-matching function is well approximated by a Gaussian with $\gamma=0.455$~\cite{JhaBoyd2010} and then,
\begin{equation}
\sinc\!\left({\Delta q\,L}/{2}\right)\simeq\exp\!\left(-\gamma{|\Delta q|\,L}/{2}\right),
\label{eq:sinc}
\end{equation}
whose Fourier transform is $\Lambda(\rho)\propto\exp[-k_p\rho^{2}/4L(\gamma-i)]$. Equation~\eqref{eq:Rrho}, then, becomes~\cite{Phehlukwayo2020}
\begin{widetext}
\begin{align}
R(x_1,x_2)={}&\mathcal{P}\int d\rho_s\,d\rho_i\,d\rho_s'\,d\rho_i'\;
  \exp\!\left[-\frac{(\rho_s+\rho_i)^{2}+(\rho_s'+\rho_i')^{2}}{16\sigma^{2}}\right]
  \exp\!\left[-\frac{(\rho_s'+\rho_i'-\rho_s-\rho_i)^{2}}{8\delta^{2}}\right]
  \nonumber\\
  &\times\exp\!\left[-\frac{k_p(\rho_s-\rho_i)^{2}}{4L(\gamma-i)}-\frac{k_p(\rho_s'-\rho_i')^{2}}{4L(\gamma+i)}\right]
  \exp\!\left\{\frac{ik_p}{4z}\Big[\rho_s^{2}-\rho_s'^{2}+\rho_i^{2}-\rho_i'^{2}-2x_1(\rho_s-\rho_s')-2x_2(\rho_i-\rho_i')\Big]\right\}
  \nonumber\\
  &\times T(\rho_s-\rho_s',\,\rho_i-\rho_i'),
\label{eq:R4}
\end{align}
\end{widetext}
with $\mathcal{P}=[4\pi k_p/L(\gamma^{2}+1)]\,(k_p/4\pi z)^{2}$ and $k_s=k_i=k_p/2$ for degenerate down-conversion. These factors describe the pump envelope, pump coherence, phase matching, free-space propagation, and atmospheric turbulence factor $T(u_1,u_2)$ respectively. 

Using quadratic approximation~\eqref{eq:quad}, the integral ~\eqref{eq:R4} is Gaussian, and evaluated analytically~\cite{Phehlukwayo2020}. With the exact law, $T$ is non-Gaussian, and we can't solve the integral analytically. Written in terms of separations $u_1=\rho_s-\rho_s'$ and $u_2=\rho_i-\rho_i'$ and the mean positions $v_1=(\rho_s+\rho_s')/2$ and $v_2=(\rho_i+\rho_i')/2$, and integrals over $v_1$ and $v_2$ are Gaussian and can be done analytically. Therefore, the Eq.~\eqref{eq:R4} becomes 
\begin{equation}
\begin{split}
R(x_1,x_2)={}&K\iint du_1\,du_2\;T(u_1,u_2)\,e^{-ik_p(x_1u_1+x_2u_2)/2z}\\
&\times\exp\!\left[-\frac{B}{4}(u_1+u_2)^{2}-\frac{(u_1-u_2)^{2}}{2\ell^{2}}\right],
\end{split}
\label{eq:reduced}
\end{equation}
with
\begin{subequations}
\label{eq:Bl}
\begin{align}
B &= ({1}/{8\sigma^{2}}) + ({1}/{2\delta^{2}}) + ({\sigma^{2}k_p^{2}}/{2z^{2}}), \label{eq:Bl_a} \\
\ell^{2} &= {4\gamma L}/{k_p}, \label{eq:Bl_b} \\
K &= 2\pi\mathcal{P}\sigma\left[{L(\gamma^{2}+1)}/{\gamma k_p}\right]^{1/2}. \label{eq:Bl_c}
\end{align}
\end{subequations}

From~\eqref{eq:alphabeta}, the atmospheric turbulence factor for non-Kolmogorov can be written as
\begin{equation}
T(u_1,u_2)=\exp\!\left[-({|u_1|^{\beta-2}+|u_2|^{\beta-2}})/{\alpha^{\beta-2}}\right]
\label{eq:Tbeta}.
\end{equation}
For $\beta=11/3$, it reduces to Kolmogorov's atmospheric turbulence factor.

\subsection{Quadratic approximation and numerical integration}
\label{sec:numerics}
For quadratic approximation (square law), $T=\exp[-(u_1^{2}+u_2^{2})/\alpha^{2}]$, Eq.~\eqref{eq:reduced} is a Gaussian integral and gives a closed form equivalent to Ref.~\cite{Phehlukwayo2020},
\begin{multline}
R(x_1,x_2)=\pi K\sqrt{\frac{2}{AC}}\\
\times\exp\!\left[-\frac{k_p^{2}(x_1+x_2)^{2}}{16z^{2}A}-\frac{k_p^{2}(x_1-x_2)^{2}}{32z^{2}C}\right],
\label{eq:closed}
\end{multline}
with $A=B+(2/\alpha^{2})$ and $C=(1/\ell^{2})+(1/\alpha^{2})$.

Because of Eq.~\eqref{eq:Tbeta}, the integral has no closed form, so we calculate it numerically (exact).  At the peak of the distribution, $x_1=x_2=0$ with $du_1du_2=\tfrac12du_+du_-$, the Eq.~\eqref{eq:reduced} becomes
\begin{multline}
R(0,0)=2K\int_0^{\infty}\!du_+\int_0^{\infty}\!du_-\;e^{-Bu_+^{2}/4-u_-^{2}/2\ell^{2}}\\
\times\exp\!\left[-\frac{|u_++u_-|^{\beta-2}+|u_+-u_-|^{\beta-2}}{(2\alpha)^{\beta-2}}\right].
\label{eq:Rnum}
\end{multline}
The double integral of Eq.~\eqref{eq:Rnum} has been calculated numerically in Python, with the adaptive integration routine \texttt{quad} of the SciPy library, first over $u_-$ and then over $u_+$. Because the integrand has a sharp corner at $u_-=u_+$, where one of the two separations is zero, we split the integral at this point. This gives the coincidence rate for every spectrum considered here, including Kolmogorov -5/3 law.

\subsection{Turbulence-free reference and normalized coincidence count}
\label{sec:reference}
For a turbulence-free channel, the lateral coherence length $\alpha\to\infty$  and, thus, $T\to1$. Then, at the peak of the distribution, Eq.~\eqref{eq:reduced} can be written as $R_0=\pi K\ell\sqrt{2/B}$. We quantify the effect of the atmospheric channel using the normalized coincidence count, which we define as the two-photon Strehl ratio, following the conventional
definition of the Strehl ratio~\cite{Peters2025},
\begin{equation}
S_2(\Cn)\equiv{R(0,0;\Cn)}/{R_0}.
\label{eq:S2}
\end{equation}
For the square law, Eq.~\eqref{eq:closed} gives
\begin{equation}
S_2^{square}=\left[1+\frac{2}{B\alpha^{2}}\right]^{-1/2}\left[1+\frac{\ell^{2}}{\alpha^{2}}\right]^{-1/2},
\label{eq:S2quad}
\end{equation}
For the exact law, $S_2^{exact}$ is the numerical value of Eq.~\eqref{eq:Rnum} divided by $R_0$. Without turbulence, it becomes unity and tends to zero when the correlation is lost.

To compare the atmospheric channels, we quote the tolerable turbulence $S_2=0.8$, at which the peak coincidence rate has lost 20\% (about 1~dB) of its turbulence-free value.

Since Eq.~\eqref{eq:closed} is a Gaussian, its $1/e$ half-width is $w_x=4z\sqrt{A}/k_p$. We define the spatial correlation delivered by atmospheric channel as the ratio of the turbulence-free width, $w_{x,0}=4z\sqrt{B}/k_p$, to the $1/e$ half-width ($w_x$)  as,
\begin{equation}
\mathcal{C}=\frac{w_{x,0}}{w_x}=\sqrt{\frac{B}{A}}=\left[1+\frac{2}{B\alpha^{2}}\right]^{-1/2}.
\label{eq:corr}
\end{equation}
The two measures given by Eq.~\eqref{eq:S2quad} and ~\eqref{eq:corr} are related by
\begin{equation}
S_2=\mathcal{C}\left[1+({\ell^{2}}/{\alpha^{2}})\right]^{-1/2}.
\label{eq:s2corr}
\end{equation}
Further, integrating Eq.~\eqref{eq:closed} over both detector positions gives as
\begin{equation}
\iint dx_1dx_2R(x_1,x_2)={16\pi^{2}Kz^{2}}/{k_p^{2}}.
\label{eq:flux}
\end{equation}
This is independent of \(A\) and \(C\), and consequently, independent of the turbulence, pump coherence and the AO correction introduced below. Thus, the atmospheric channel redistributes the coincidence pairs over the detection plane without changing their total number of coincidence count rate. Increasing atmospheric turbulence, the coincidence count distribution will become broader and its peak decreases accordingly. Our model assumes propagation through an ideal atmospheric channel. Here, we neglected the losses due to absorption, scattering out of the beam, and finite detector apertures.
\section{Zernike-based wavefront correction}
\label{sec:zernike}
Modifying the source can protect the turbulence effect only up to a point, but AO can mitigate this turbulence by measuring the phase and subtracting it with a deformable mirror or a spatial light modulator~\cite{Hardy1998,Tyson2015}. The adaptive correction can remove only a finite number of wavefront shapes,  over a circular aperture of the Zernike polynomials~\cite{Zernike1934,Noll1976}. In this section, we describe the working of AO and find the gain in lateral coherence length $\alpha$.

\subsection{Zernike modes and residual phase}
\label{sec:modal}
Over a circular aperture of diameter $D$, the distorted phase is expanded as~\cite{Noll1976}
\begin{equation}
\phi(\rho,\theta)=\sum_{j=1}^{\infty}a_j\,Z_j(2\rho/D,\theta),
\label{eq:expansion}
\end{equation}
where $Z_j$ is the Zernike polynomial with Noll's index $j$. After removing the $J$ modes , the residual mean-square phase is~\cite{Noll1976}
\begin{equation}
\Delta_J=c_J\left({D}/{r_0}\right)^{5/3},
\label{eq:noll}
\end{equation}
where $r_0$ is the Fried parameter~\cite{Fried1966} and  $c_J$ is Noll's coefficient (Table~\ref{tab:kappa}). For Kolmogorov turbulence, the structure function is $D(\rho)=6.88(\rho/r_0)^{5/3}$, and compare with Eq.~\eqref{eq:alphaK} gives
\begin{equation}
r_0=(3.44)^{3/5}\alpha=2.10\,\alpha .
\label{eq:r0alpha}
\end{equation}

\subsection{Generalized Fried parameter}
\label{sec:gain}
After correction, the residual structure function follows the -5/3 law up to a correlation length $\lcorr$ and saturates at $2\Delta_J$. Cagigal and Canales~\cite{CagigalCanales2000} described it by a generalized Fried parameter $\rho_0$,
\begin{equation}
D^{\rm res}(\rho)\simeq
\begin{cases}
6.88\,(\rho/\rho_0)^{5/3}, & \rho\lesssim\lcorr,\\
2\Delta_J, & \rho\gtrsim\lcorr,
\end{cases}
\label{eq:Dres}
\end{equation}
where $\lcorr$ fixed by the meeting point of the two branches, $6.88(\lcorr/\rho_0)^{5/3}=2\Delta_J$. From simulations of corrected wavefronts, they obtained $\lcorr\simeq0.286\,J^{-0.362}D$. From Eq.~\eqref{eq:noll}, the ratio of generalized Fried parameter ($\rho_0$) and Fried parameter ($r_0$) is defined as the gain 
\begin{equation}
\kappa_J\equiv{\rho_0}/{r_0}=0.286\left({3.44}/{c_J}\right)^{3/5}J^{-0.362}.
\label{eq:kappaK}
\end{equation}
The effective lateral coherence length after mitigating the atmospheric turbulence is $\alpha^{\rm{eff}}=\kappa_J\alpha .$
Table~\ref{tab:kappa} shows the gain $\kappa_J$ at the complete radial orders. Since turbulence enters the coincidence rate only through $\alpha\propto(\Cn)^{-3/5}$, the corrected rate related to the uncorrected rate as,
\begin{equation}
R^{\rm AO}\big(x_1,x_2;\Cn\big)=R\big(x_1,x_2;\Cn/\kappa_J^{5/3}\big),
\label{eq:shift}
\end{equation}
and every quantity plotted against $\Cn$ on a logarithmic axis is displaced by $\tfrac53\log_{10}\kappa_J$ decades. We take $J=136$, all modes up to radial order $n=15$, which gives $\kappa_{136}=2.71$ and a displacement of 0.72 decades. This number of mode is comparable to the 140 actuators of a commercial deformable mirror~\cite{Bifano2011} and well within the resolution of a liquid-crystal modulator. The $\lcorr$ was fitted to simulations with $J\le81$~\cite{CagigalCanales2000} and $J=136$ is an extrapolation of it.

\begin{table}[t]
\caption{Noll's coefficient $c_J$~\cite{Noll1976}, the gain $\kappa_J$ of Eq.~\eqref{eq:kappaK}, and the resulting displacement of the coincidence rate along the turbulence axis, at the complete radial orders $n$ (Kolmogorov turbulence).}
\label{tab:kappa}
\begin{ruledtabular}
\begin{tabular}{rrccc}
$n$ & $J$ & $c_J$ & $\kappa_J$ & $\tfrac{5}{3}\log_{10}\kappa_J$ (decades)\\
\colrule
1  &   3 & 0.134   & 1.35 & 0.22 \\
2  &   6 & 0.0648  & 1.62 & 0.35 \\
3  &  10 & 0.0401  & 1.80 & 0.42 \\
4  &  15 & 0.0279  & 1.93 & 0.48 \\
6  &  28 & 0.0164  & 2.11 & 0.54 \\
9  &  55 & 0.00916 & 2.35 & 0.62 \\
12 &  91 & 0.00592 & 2.55 & 0.68 \\
15 & 136 & 0.00418 & 2.71 & 0.72 \\
\end{tabular}
\end{ruledtabular}
\end{table}

\subsection{Extension to non-Kolmogorov turbulence}
\label{sec:gainbeta}
In this section, we write and derive all the components for non-kolmogorov turbulence using non-kolmogorov power spectrum~\eqref{eq:powerlaw}.

The phase structure function  for general power-law spectrum is written as~\cite{Rao2000}
\begin{align}
D(\rho)=A_\beta\left({\rho}/{r_{\beta0}}\right)^{\beta-2}, \end{align}
with 
\begin{align}
A_\beta=2\left[\frac{8}{\beta-2}
\Gamma\left(\frac{2}{\beta-2}\right)\right]^{(\beta-2)/2}.
\label{eq:Abeta}
\end{align}
On comparing the generalized structure function with Eq.~\eqref{eq:alphabeta}, where \(D(\rho)=2(\rho/\alpha)^{\beta-2}\), we find
$r_{\beta0}=
\left(A_\beta/2\right)^{1/(\beta-2)}
\alpha
\label{eq:r0alphabeta}$.
For \(\beta=11/3\), the relation becomes \(r_0\simeq2.1\alpha\).

\textbf{\emph{Zernike variances:}} The variance of a Zernike coefficient is calculated by integrating the phase power spectrum weighted by the squared modulus of the Fourier transform of the corresponding pupil-weighted Zernike polynomial~\cite{Noll1976} and written as \cite{Noll1976,Boreman1996}
\begin{equation}
\langle a_j^2\rangle=K_\beta\,\frac{(n+1)\,\Gamma(n+1-\beta/2)}{\Gamma^{2}(1+\beta/2)\,\Gamma(n+2+\beta/2)}\left(\frac{D}{r_0}\right)^{\beta-2},
\label{eq:zvar}
\end{equation}
with 
\begin{align}
K_\beta=\frac{A_\beta\,\Gamma(\beta+1)\,\Gamma^{2}(\beta/2)}{2^{\beta-1}\pi}\,\sin\frac{\pi(\beta-2)}{2}.
\end{align}
The residual variance after correcting $J$ modes is $\Delta_J=c_J(\beta)(D/r_0)^{\beta-2}$ with
\begin{equation}
c_J(\beta)=\frac{A_\beta\,\Gamma(\beta/2)\,\Gamma(\beta+1)}{2^{\beta-1}\,\Gamma^{2}(1+\beta/2)\,\Gamma(2+\beta/2)}-\sum_{j=2}^{J}\frac{\langle a_j^2\rangle}{(D/r_0)^{\beta-2}},
\label{eq:cJbeta}
\end{equation}
With the help of Eq.~\eqref{eq:cJbeta}, we reproduce Noll's coefficients with error of 0.5\%. The exponent $\beta$ changes the variance, and decide how AO corrects it.

\textbf{\emph{Correlation length and gain:}} We determine the correlation length by simulating wavefront numerically. Following Cagigal and Canales~\cite{CagigalCanales2000}, each wavefront is  sum of Zernike modes, \(Z_2,\ldots,Z_{561}\), and evaluated on a \(128\times128\) grid. The Zernike coefficients are generated with the variances given by Eq.~(40) and the correlations determined by the phase spectrum~\cite{Zernike1934,WangMarkey1978,Roddier1990}.

After correcting the first \(J\) modes, only the Zernike modes \(Z_{J+1},\ldots,Z_{561}\) remain. The residual phase structure function is then obtained by averaging over the statistical distribution of the coefficients of these remaining modes. At small separations, the resulting structure function is fitted to the power law \(A_\beta(\rho/\rho_0)^{\beta-2}\), as given in Eq.~(36). We define \(l_{\mathrm{corr}}\) as the separation at which this fitted function reaches \(2\Delta_J\), where \(\Delta_J\) is the residual mean-square phase error after correcting \(J\) modes. Repeating this procedure for different values of \(J\), from 6 to 81, gives the dependence of \(l_{\mathrm{corr}}\) on the number of corrected modes. A power-law fit to these results gives
\begin{align}
l_{\mathrm{corr}}=a_\beta J^{-b_\beta}D , 
\end{align}
where $a_\beta=(0.2998-0.0422x+0.0017x^2)$, $b_\beta=(0.3537+0.1348x-0.1082x^2)$ with $x=\beta-3.5$.
For Kolmogorov law, our simulation gives $l_{corr}=0.293\,J^{-0.373}D$ which is 3\% different with the result, $l_{corr}=0.286\,J^{-0.362}D$, shown by Cagigal and Canales~\cite{CagigalCanales2000} which arises because they used approximate value of Noll's coefficients. Using Eq.~\eqref{eq:Dres}, we define the gain for non-Kolmogorov turbulence as 
\begin{equation}
\kappa_J(\beta)=\rho_{0\beta}/r_{0\beta}=\left({A_\beta}/{2c_J(\beta)}\right)^{1/(\beta-2)}a_\beta\,J^{-b_\beta}.
\label{eq:kappabeta}
\end{equation} 
Our modified lateral coherence length is multiple of $\alpha$ with the gain $\kappa_J(\beta)$ and, so, the Eq.~\eqref{eq:shift} becomes
\begin{equation}
R^{AO}\big(x_1,x_2;\Cn\big)=R\big(x_1,x_2;\Cn/\kappa_J^{\beta-2}\big).
\label{eq:shiftbeta}
\end{equation}
The modified lateral coherence length gives shift (gain) of $(\beta-2)\log_{10}\kappa_J$ decades on the logarithm of atmospheric turbulence strength $C_n^2$, which is same for every pump. We use the logarithm of atmospheric turbulence strength to reduce its value from exponential to integer. 
\section{Results}
\label{sec:results}
We will discuss the results obtained using the analysis shown in the previous sections. We consider pump wavelength $\lambda_p=405$~nm, the crystal length $L=5$~mm, the beam waist $\sigma=1$~cm, and the propagation distance $z=20$~km. We varied the turbulence strength from $10^{-17}\units$ to  $10^{-10}\units$. The pump coherence length $\delta$ is infinite for fully coherent pump while for partially coherent pump we consider $\delta=0.0253$~mm. As spectral exponent $\beta$ varies from $3 < \beta < 4$, so we take its range from $3.1$ to $3.9$.

\subsection{Coincidence counts against detector position}
\label{sec:scan}

\begin{figure*}[t]
\centering
\includegraphics[width=\textwidth]{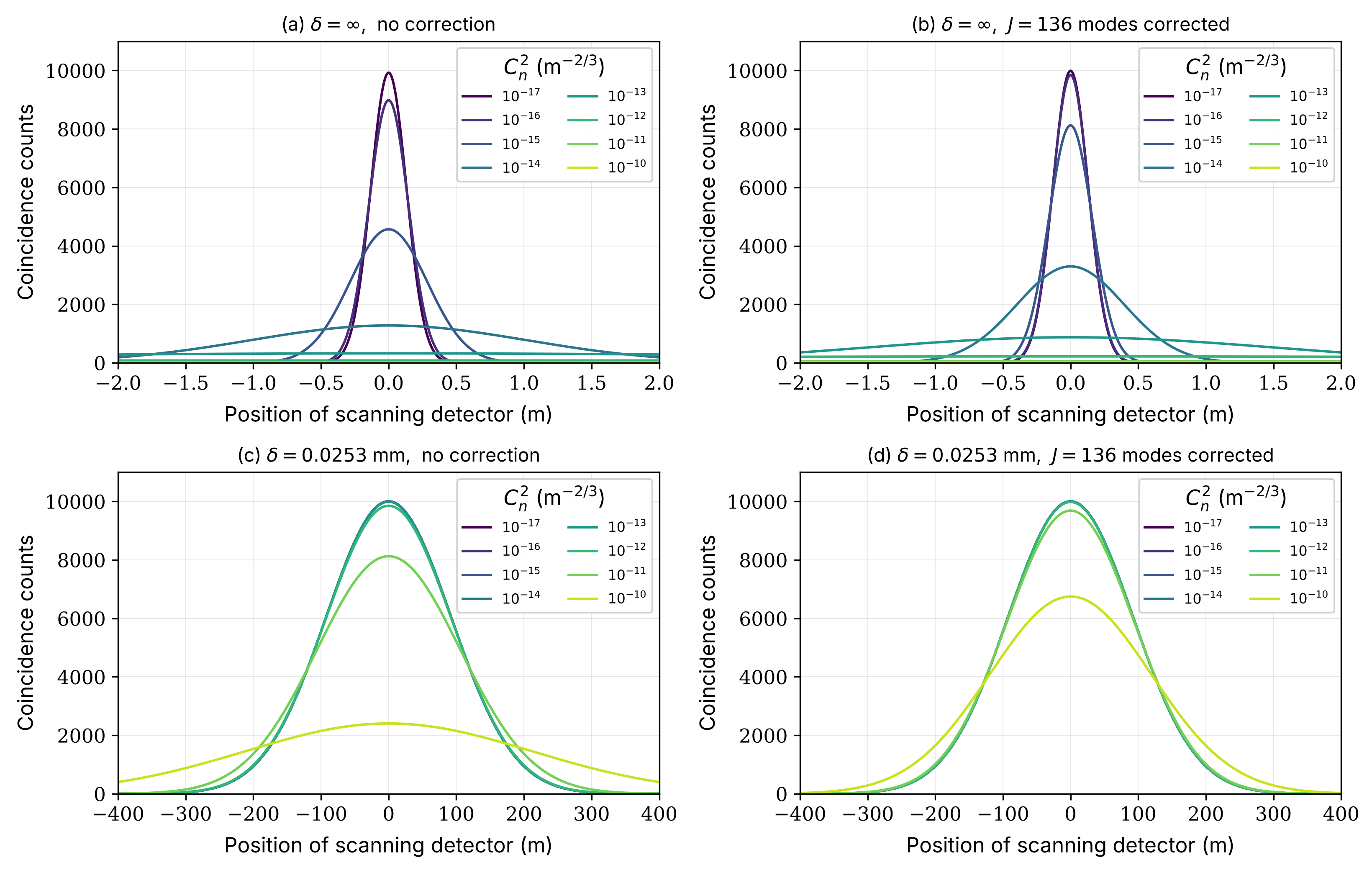}
\caption{Coincidence counts against the position  of the scanning detector, for Kolmogorov turbulence of strength $\Cn=10^{-17}$ to $10^{-10}\units$ at $z=20$~km.}
\label{fig:scan}
\end{figure*}

The quantum correlation between the entangled photon pairs is shown by the Eq.~\eqref{eq:closed} as the coincidence count rate. To compare the results with other pump coherence length at equal scale, we normalize the coincidence count rate to the turbulence-free peak $R_0$ of the same source (Sec.~\ref{sec:reference}), with the common scale $N_0=10^4$. Hence, the coincidence count is
\begin{equation}
\begin{split}
\tilde R_\delta(x_2)&=N_0\,{R(0,x_2)}/{R_0}\\
&=N_0\,S_2\exp\!\left[-{k_p^{2}x_2^{2}}(A+2C)/32z^2AC\right].
\end{split}
\label{eq:scan}
\end{equation}
Figure~\ref{fig:scan} represents the coincidence count at a given detector position before and after AO correction. The partially coherent pump beam maintains the quantum correlation in also strong turbulent region but it comes with a cost. 
Since $R_0\propto B^{-1/2}$, their turbulence-free peaks are in the ratio $\sqrt{B_\delta/B_\infty}$. The coincidence count is recorded in experiment as $N=\eta_s\eta_i\,\Delta A_1\Delta A_2\,\tau R$, where $\eta_b$ are the detector efficiencies, $\Delta A_b$ the collection areas, and $\tau$ the integration time. Thus, the fully coherent pump produces a higher peak rate over a narrower range of detector positions and the partially coherent pump a much lower peak rate over a wider range. If we  want the same coincidence count rate  for fully coherent pump by fixing $\Delta A$ and $\eta$, partially coherent pump have to be measured for a longer time by the same factor $\sqrt{B_\delta/B_\infty}$. This corresponds to the increase in transmission time noted in Ref.~\cite{Phehlukwayo2020}.

The coincidence count of the both pumps also degrade differently while increasing the turbulence strength. It depends on how the configuration of the pumps, beam waist $\sigma$  and transverse coherence length $\delta$ of the pump, dominates the lateral coherence length $\alpha$ of the atmospheric turbulence. For fully coherent pump (i.e., $\delta \to \infty$), the turbulence term ($2/\alpha^2$) exceeds the pump term ($1/8\sigma^2$). When $\Cn>3.3\times10^{-16}\units$, the correlation degrades rapidly and, in strong turbulence, it is completely lost. For the partially coherent pump ($\delta=0.0253$~mm), the pump term $1/2\delta^2$ is not exceeding the turbulence term $(2/\alpha^2)$ until $\Cn=2.2\times10^{-11}\units$. So, the maximum value of coincidence count degrades little in moderate turbulence and falls appreciably only beyond it. Hence, the partially coherent pump appears insensitive to the turbulence strength~\cite{Phehlukwayo2020} in moderate turbulence region. AO increases the value of lateral coherence length $\alpha$ by $\kappa_J$ times, so it prevents from exceeding the pump terms and make it even more robust in moderate to strong turbulence as shown in Fig.~\ref{fig:scan}(b) and~\ref{fig:scan}(d). 

\subsection{Exact law and quadratic approximation for Kolmogorov turbulence}
\label{sec:quad}

\begin{figure*}[t]
\centering
\includegraphics[width=\textwidth]{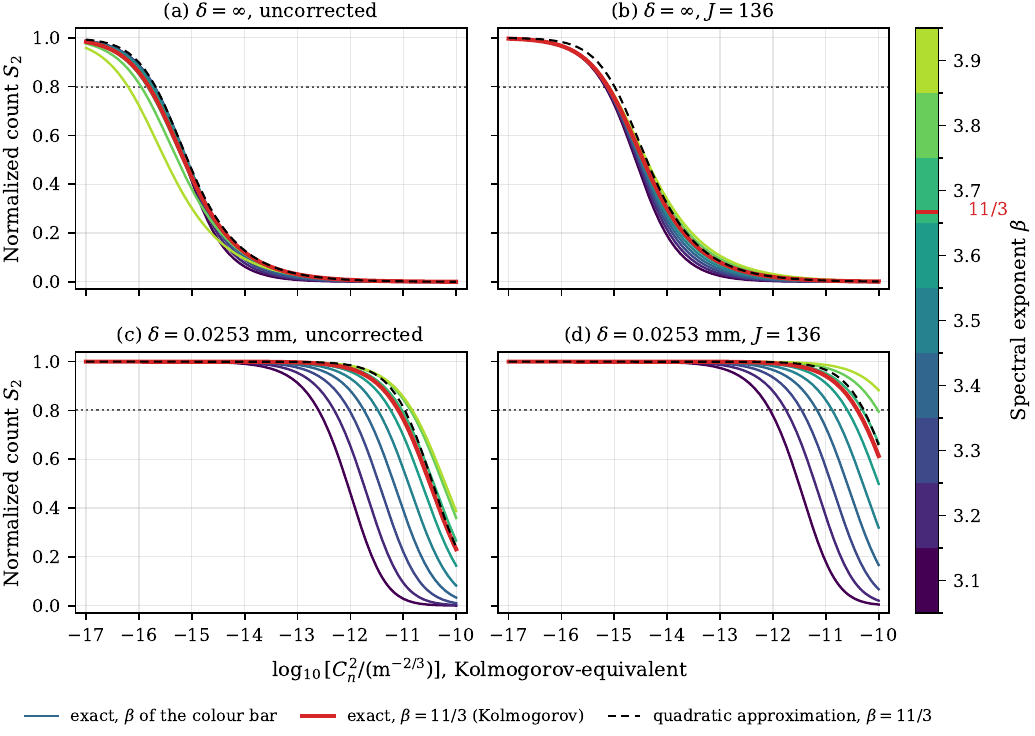}
\caption{Normalized coincidence count $S_2$ against the Kolmogorov-equivalent turbulence strength, Eq.~\eqref{eq:Rbeta}, for the spectral exponents $\beta=3.1,3.2,\ldots,3.9$ (color bar) and for Kolmogorov turbulence, $\beta=11/3$ (red), dashed line for quadratic approximation, Eq.~\eqref{eq:S2quad} and dotted line for $S_2=0.8$, the level at which the tolerable turbulence is quoted.}
\label{fig:S2}
\end{figure*}

\begin{figure}[t]
\centering
\includegraphics[width=\columnwidth]{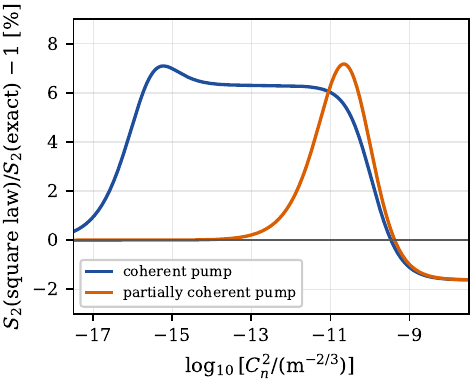}
    \caption{Relative overestimate of the normalized coincidence count by the square law, $S_2(\text{square law})/S_2(\text{exact})-1$, at the same turbulence strength, for the fully coherent pump (blue) and the partially coherent pump, $\delta=0.0253$~mm (orange).}
\label{fig:kolsq}
\end{figure}

For Kolmogorov turbulence, the closed-form expression of Ref.~\cite{Phehlukwayo2020} replaces the exponent (5/3) of the phase structure function by (2) [Eq.~\eqref{eq:quad}]. Figure~\ref{fig:kolsq} compares the normalized coincidence counts obtained using the exact structure function and its quadratic approximation. The relative error is defined as $
[(S_2^{\rm square}-S_2^{\rm exact})/
S_2^{\rm exact}]\times100\%.$
The maximum relative error is approximately $(7.1\%)$ for both pump configurations. In the regime $(\ell\ll\alpha\ll B^{-1/2})$, the relative error approaches $(6.3\%)$ for the fully coherent pump. For $(\alpha\ll\ell)$, it approaches $(-1.6\%)$ for both pumps.
We further quantify the difference in the tolerable turbulence strengths predicted by the two models through
\begin{equation}
\Delta\equiv\log_{10}\frac{C_n^2(\text{square law})}
{C_n^2(\text{exact})}
=\frac53\log_{10}\frac{\alpha_{\rm ex}}{\alpha_{\rm sq}}.
\label{eq:dquad}
\end{equation}
Here, \(\alpha_{\rm ex}\) and \(\alpha_{\rm sq}\) denote the lateral coherence lengths for the exact Kolmogorov structure function and its quadratic approximation, respectively. Both are evaluated at the same tolerable coincidence count, \(S_2=0.8\). To obtain an analytical expression for \(\Delta\), we expand the exponential turbulence factor given by Eq.~\eqref{eq:Tbeta} upto first order. Then, for the exact Kolmogorov structure function we get,

\begin{equation}
1-S_2\simeq
{
(\langle |u_1|^{5/3}\rangle+
\langle |u_2|^{5/3}\rangle)}/
{\alpha_{\rm ex}^{5/3}}.
\label{eq:weak_exact}
\end{equation}

The transverse separations \(u_1\) and \(u_2\) follow identical zero-mean Gaussian distributions with variance \(w^2/2\). The absolute moment of order  $p(\equiv\beta-2)$ of such a Gaussian variable is

\begin{align}
\langle |u|^p\rangle
=\frac{1}{\sqrt{\pi}w}
\int_{-\infty}^{\infty}
|u|^p e^{-u^2/w^2}\,du \nonumber
=w^p\frac{\Gamma[(p+1)/2]}{\sqrt{\pi}}.
\label{eq:gaussian_moment}
\end{align}

Substituting \(p=5/3\) and using the identical distributions of \(u_1\) and \(u_2\), Eq.~\eqref{eq:weak_exact} becomes

\begin{equation}
1-S_2\simeq
g\left({w}/{\alpha_{\rm ex}}\right)^{5/3},
\label{eq:exact_approx}
\end{equation}
where $g={2\Gamma(4/3)}/{\sqrt{\pi}}
\simeq 1.008.$
For the quadratic approximation, the first-order expansion similarly gives

\begin{equation}
1-S_2\simeq
{(\langle u_1^2\rangle+
\langle u_2^2\rangle)}/{\alpha_{\rm sq}^2}
=
\left({w}/{\alpha_{\rm sq}}\right)^2,
\label{eq:square_approx}
\end{equation}
where we have used \(\langle u_1^2\rangle=\langle u_2^2\rangle=w^2/2\). At the same normalized coincidence count, Eqs.~\eqref{eq:exact_approx} and \eqref{eq:square_approx} gives as

\begin{equation}
\alpha_{\rm ex}={w}
\left({g}/{(1-S_2)}\right)^{3/5},
\end{equation}
and 
\begin{align}
\alpha_{\rm sq}={w}\left({1-S_2}\right)^{-1/2}.
\end{align}
Substituting these expressions into Eq.~\eqref{eq:dquad}, we obtain

\begin{equation}
\Delta\simeq
\log_{10}g+
\frac{1}{6}\log_{10}
\left(\frac{1}{1-S_2}\right).
\label{eq:delta_analytical}
\end{equation}

The analytical estimate of \(\Delta\) is independent of the source-width parameter \(w\) which, in             turn, implies that  \(\Delta\) is independent of the pump coherence length $\delta$. At the tolerable coincidence level \(S_2=0.8\), Eq.~\eqref{eq:delta_analytical} gives 
$\Delta\simeq 0.120~\text{decades}$ as shown in Fig.~\ref{fig:S2}.
This agrees closely with the numerical values of $\Delta=$ 0.1244 and 0.1204 decades obtained for fully and partially coherent pump illumination, respectively.
 
\subsection{Role of the turbulence spectrum}
\label{sec:S2}
 
\begin{table*}[t]
\caption{Non-Kolmogorov turbulence. Equal-scintillation ratio $R_\beta$ of Eq.~\eqref{eq:Rbeta} (in $\mathrm{m}^{11/3-\beta}$), coherence-length constant $c_\beta$ of Eq.~\eqref{eq:alphabeta}, residual-variance coefficient $c_{136}$ of Eq.~\eqref{eq:cJbeta}, gain $\kappa_{136}$ of Eq.~\eqref{eq:kappabeta}, the resulting shift $(\beta-2)\log_{10}\kappa_{136}$ tolerable turbulence ($S_2=0.8$) without correction and with $J=136$ modes corrected, from the exact integral.}
\label{tab:nonkol}
\begin{ruledtabular}
\begin{tabular}{cccccccccc}
 & & & & & & \multicolumn{2}{c}{$\delta=\infty$} & \multicolumn{2}{c}{$\delta=0.0253$~mm} \\
\cline{7-8}\cline{9-10}
$\beta$ & $R_\beta$ & $c_\beta$ & $c_{136}$ & $\kappa_{136}$ & Shift (decades) & Uncorrected & $J=136$ & Uncorrected & $J=136$ \\
\colrule
3.1 & 0.67 & 0.073 & 0.0499 & 3.15 & 0.55 & $1.9\times10^{-16}$ & $6.7\times10^{-16}$ & $2.5\times10^{-13}$ & $8.9\times10^{-13}$ \\
3.2 & 0.51 & 0.139 & 0.0339 & 2.90 & 0.55 & $2.0\times10^{-16}$ & $7.0\times10^{-16}$ & $5.0\times10^{-13}$ & $1.8\times10^{-12}$ \\
3.3 & 0.51 & 0.204 & 0.0228 & 2.71 & 0.56 & $2.0\times10^{-16}$ & $7.2\times10^{-16}$ & $9.6\times10^{-13}$ & $3.5\times10^{-12}$ \\
3.4 & 0.57 & 0.271 & 0.0151 & 2.58 & 0.58 & $1.9\times10^{-16}$ & $7.4\times10^{-16}$ & $1.8\times10^{-12}$ & $6.9\times10^{-12}$ \\
3.5 & 0.68 & 0.350 & 0.00974 & 2.52 & 0.60 & $1.9\times10^{-16}$ & $7.4\times10^{-16}$ & $3.3\times10^{-12}$ & $1.3\times10^{-11}$ \\
3.6 & 0.85 & 0.452 & 0.00605 & 2.54 & 0.65 & $1.7\times10^{-16}$ & $7.5\times10^{-16}$ & $5.8\times10^{-12}$ & $2.6\times10^{-11}$ \\
$11/3$ & 1.00 & 0.546 & 0.00426 & 2.60 & 0.69 & $1.5\times10^{-16}$ & $7.6\times10^{-16}$ & $8.1\times10^{-12}$ & $4.0\times10^{-11}$ \\
3.7 & 1.09 & 0.607 & 0.00353 & 2.65 & 0.72 & $1.4\times10^{-16}$ & $7.6\times10^{-16}$ & $9.5\times10^{-12}$ & $5.0\times10^{-11}$ \\
3.8 & 1.42 & 0.899 & 0.00183 & 2.96 & 0.85 & $1.1\times10^{-16}$ & $7.7\times10^{-16}$ & $1.4\times10^{-11}$ & $9.7\times10^{-11}$ \\
3.9 & 1.89 & 1.744 & 0.000713 & 3.82 & 1.10 & $6.2\times10^{-17}$ & $7.9\times10^{-16}$ & $1.5\times10^{-11}$ & $1.9\times10^{-10}$ \\
\end{tabular}
\end{ruledtabular}
\end{table*}
Figure~\ref{fig:S2} and Table~\ref{tab:nonkol} compare the spectra at equal scintillation, Eq.~\eqref{eq:Rbeta}. Scintillation comes mainly from eddies of about the Fresnel size, $\rho_F=(\lambda_sz/2\pi)^{1/2}=5.1$~cm, since much larger eddies change mainly the phase and much smaller ones are weak. We find that, all spectra are   equally strong near $\rho_F$, and for fully coherent pump, width $w\simeq2\sqrt2\,\sigma=2.8$~cm, close to $\rho_F$. Therefore, all spectra give about the same phase difference, and the tolerable turbulence changes little with $\beta$ [Fig.~\ref{fig:S2}(a)]. For the partially coherent pump, $w\simeq(2\delta^2+\ell^2/2)^{1/2}=40~\mu$m, far below $\rho_F$ and the separations $D\propto\rho^{\beta-2}$ degrade much more for steep spectra than for shallow spectra, so the tolerable turbulence spreads over 1.8 decades[Fig.~\ref{fig:S2}(c)].

As $\beta \to 4$, the fully coherent pump becomes much more sensitive to turbulence [Fig.~\ref{fig:S2}(a)]. A pure power law has no outer scale to limit the size of the eddies, and the phase of the largest eddies grows without bound as $\beta\to4$. A large eddy produces a slowly varying phase across the transverse separations relevant to the coincidence count. Its contribution to the phase structure function \(D\) increases as \(\rho^2\). This effect is significant over the \(2.8\,\mathrm{cm}\) transverse scale of the fully coherent pump, but negligible over the \(40\,\mu\mathrm{m}\) scale of the partially coherent pump, which is therefore much less affected. After adaptive-optics correction, this additional sensitivity is largely removed because the AO corrector compensates the lowest-order aberrations, particularly tip and tilt. With $J=136$ the curves of the fully coherent pump nearly coincide [Fig.~\ref{fig:S2}(b)], its tolerable turbulence differs between $\beta=3.1$ and 3.9 by only 0.07 decades, compared to 0.50 decades without correction.

\subsection{Gains from partial coherence and from correction}
\label{sec:beta}

\begin{figure*}[t]
\centering
\includegraphics[width=\textwidth]{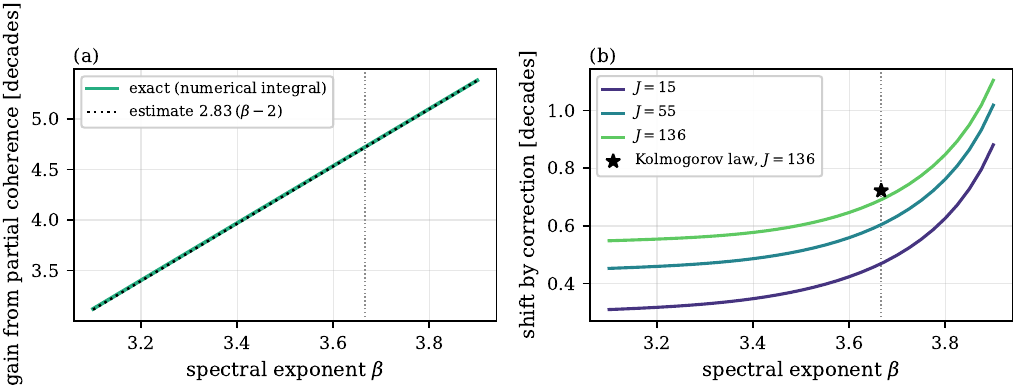}
\caption{(a) Gain from partial coherence at $S_2=0.8$, $\log_{10}\Cn(\delta=0.0253~\mathrm{mm})-\log_{10}\Cn(\delta=\infty)$. Solid line is exact, from the numerical integral, Eq.~\eqref{eq:Rnum} and Dotted line is the estimate $2.83(\beta-2)$ of Eq.~\eqref{eq:pumpgain}. (b) Shift $(\beta-2)\log_{10}\kappa_J$ of the coincidence response by correction of $J=15$, 55, and 136 modes, Eqs.~\eqref{eq:kappabeta} and \eqref{eq:shiftbeta}. star is Kolmogorov law, Eq.~\eqref{eq:kappaK}, for $J=136$. and Dotted vertical lines is Kolmogorov turbulence.}
\label{fig:beta}
\end{figure*}

Figure~\ref{fig:beta}(a) shows the comparison of  gain in partially coherent pump ($\delta=0.0253$~mm) and fully coherent pump. At fixed $\beta$, Eqs.~\eqref{eq:alphabeta} give $\Cn\propto\alpha^{-(\beta-2)}$, and the gain is 
\begin{equation}
\Delta\log_{10}\Cn=(\beta-2)\log_{10}{(\alpha_\infty}/{\alpha_\delta)}\simeq2.83\,(\beta-2).
\label{eq:pumpgain}
\end{equation}
The ratio $\alpha_\infty/\alpha_\delta\simeq$ is 680 and the factor $\beta-2$ turns this length ratio into a turbulence strength ratio. Since $D\propto\rho^{\beta-2}$, so the steeper the spectrum makes  shorter the separation. 
Steep spectra carry most of their phase in the lowest modes,and AO corrector removes it first. Hence, the first six modes give 68\% shift of the $J=136$ at $\beta=3.9$, but only give 36\% at $\beta=3.1$. In partially coherent pump, which affects most from shallow spectra, AO correction broaden the spread of the tolerable turbulence over $\beta$ from 1.8 to 2.3 decades.

\subsection{Number of corrected modes}
\label{sec:modes}

\begin{figure*}[t]
\centering
\includegraphics[width=\textwidth]{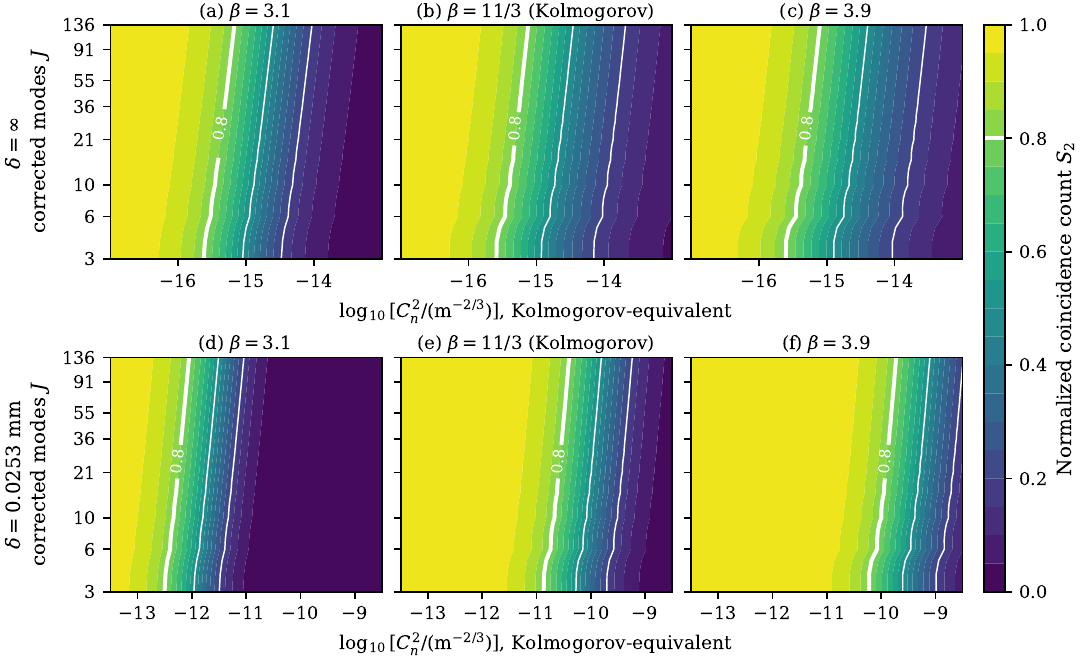}
\caption{Normalized coincidence count $S_2$ (color) against the Kolmogorov-equivalent turbulence strength and the number $J$ of corrected Zernike modes, for $\beta=3.1$, $11/3$, and 3.9 (columns) and for $\delta=\infty$ (top row) and $\delta=0.0253$~mm (bottom row), from the exact integral and the gain of Eq.~\eqref{eq:kappabeta}. Thick white line for $S_2=0.8$, thin white lines for $S_2=0.5$ and 0.2.}
\label{fig:modes}
\end{figure*}
In Fig.~\ref{fig:modes}, $S_2$ changes with the  corrected modes $J$, and AO replaces $\alpha$ by $\kappa_J\alpha$, so it moves towards stronger turbulence by $(\beta-2)\log_{10}\kappa_J$ decades, for both pumps. Most of this shift comes from the correction lower modes and at $J=21$, it already give 63\%, 73\%, and 83\% of the $J=136$ shift for $\beta=3.1$, 11/3, and 3.9. After that the remaining phase is spread over many modes, so every doubling of $J$ corrects only about 0.07 decades. For more correction, we need the lager modes as we take $J=136$. Since AO correction was fitted for $6\le J\le81$, hence the map is only indicative for $J<6$.

\subsection{Pump coherence and AO correction together}
\label{sec:together}

\begin{figure*}[t]
\centering
\includegraphics[width=\textwidth]{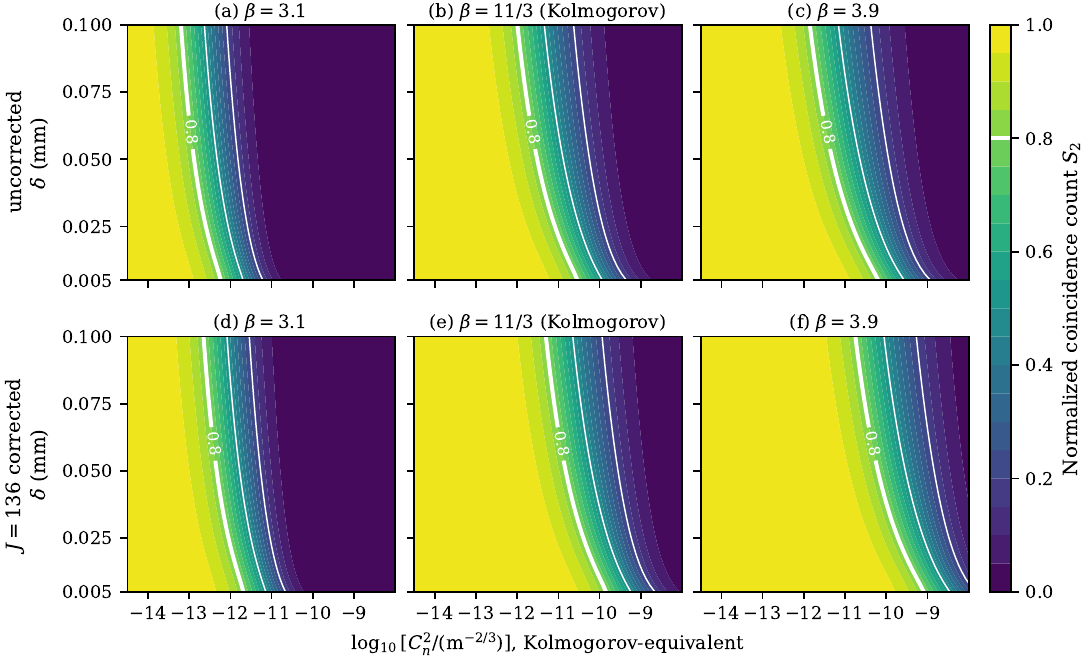}
\caption{Normalized coincidence count $S_2$ (color) against the Kolmogorov-equivalent turbulence strength and the pump coherence length $\delta$, without correction (top row) and with $J=136$ modes corrected (bottom row), for $\beta=3.1$, $11/3$, and 3.9 (columns), from the exact integral. Thick white line: $S_2=0.8$; thin white lines: $S_2=0.5$ and 0.2.}
\label{fig:deltamap}
\end{figure*}

In Fig.~\ref{fig:deltamap}, we show the combined effect of the two approaches of pump coherence and AO correction tohether. Without AO correction, decreasing the pump coherence length $\delta$  moves $S_2=0.8$ to stronger turbulence, but the gain saturates. Because, the width $w\simeq(2\delta^2+\ell^2/2)^{1/2}$ (Sec.~\ref{sec:S2}) cannot fall below $\ell/\sqrt2=17~\mu$m, so it drops only from 142~$\mu$m to 19~$\mu$m, and the shift is close to $(\beta-2)\log_{10}(\alpha_\infty/\alpha_\delta)$ of this ratio, as in Eq.~\eqref{eq:pumpgain}. The peak rate, however, keeps falling in proportion to $\delta$ (Sec.~\ref{sec:reference}). A coherence length much shorter than $\ell$, therefore, costs rate but gives little robustness. With AO, $S_2$ moves to stronger turbulence by $(\beta-2)\log_{10}\kappa_{136}$ for both pump, same for every $\delta$. The partially coherent pump ($\delta=0.0253$~mm) tolerates 4.72 decades more turbulence than the fully coherent, and AO add another 0.69 decades for kolmogorov turbulence.

\section{Discussion and conclusion}
\label{sec:conclusion}

We studied that how coherent pump and adaptive wavefront correction affect the propagation of photon pairs through non-Kolmogorov atmospheric turbulence. Using the exact phase structure function, we simulate the non-Kolmogorov atmospheric turbulence with the help of generalized power-law spectra. The coincidence rate is governed by the relation between the channel coherence length $\alpha$ and the characteristic width $w$ of the transverse separations sampled by the source. When $\alpha$ is larger than $w$, the effect of turbulence on the coincidence rate is relatively small.

We find that, under weak turbulence, a fully coherent pump provides a higher peak coincidence rate, whereas under moderate-to-strong turbulence, a partially coherent pump better maintains the coincidence rate. For $\delta=0.0253$~mm, the gain is $2.83(\beta-2)$ decades in stronger turbulence, but its peak rate is lower by a factor of approximately 781. This reduction can be compensated by longer integration time. By comparison, correction of 136 Zernike modes provides a gain of 0.55 to 1.10 decades without reducing the coincidence rate in our model.

We also studied the turbulence spectra ($\beta$) for both pumps. We find that at centimeter scale relevant to fully coherent pump, effect of spectra  is nearly same except for the steepest spectra. At micrometer scale relevant to partially coherent pump, spectral differences are large, which is varying 1.8 decades between $\beta=3.1$ and 3.9 at tolerable turbulence. The quadratic approximation of Ref.~\cite{Phehlukwayo2020} also check against our exact numerical method and the relative errors below 7\% in the coincidence rate and 0.12 decades in the tolerable turbulence, so the exact integral [Eq.~\eqref{eq:Rnum}] is required for all spectral exponents.

The present model has potential applications in entanglement-based quantum communication protocols, such as quantum key distribution (QKD) and quantum teleportation. These protocols rely on the availability of entangled photon pairs. By improving the coincidence rate through pump coherence control and adaptive wavefront correction, our approach can increase the availability of detected photon pairs under atmospheric turbulence.

\section*{Acknowledgment}
VKP acknowledges the financial support provided by the University Grants Commission (UGC) through the Non-NET Fellowship at Banaras Hindu University (BHU). DKM acknowledges financial support from I-Hub Quantum Technology Foundation, IISER Pune for the Chanakya Doctoral Fellowship grant (I-HUB/DF/2022-23/04), Institution of Eminence (IoE), Banaras Hindu University, Varanasi, India, and Ministry of Education, Government of India for the SPARC grant (No. SPARC/2025-2026/P4343, dated: 20/05/2026). The authors acknowledge the use of generative AI tool for the purposes of literature search and language editing of the manuscript. 

\bibliographystyle{apsrev4-2}
\bibliography{references}

\end{document}